\documentclass[conference,10pt,letterpaper]{IEEEtran}
\IEEEoverridecommandlockouts
\usepackage{amsmath,amssymb}
\usepackage{graphicx,booktabs,cite,xcolor}

\usepackage{float}
\floatstyle{ruled}
\newfloat{algorithm}{t}{loa}
\floatname{algorithm}{Algorithm}
\usepackage{balance}
\usepackage{tikz}
\usetikzlibrary{arrows.meta,calc,decorations.pathreplacing}
\usepackage{microtype}
\usepackage[hidelinks]{hyperref}
\hypersetup{pdftitle={ScoreCollage: Scalable Channel Estimation with Local Diffusion Priors},pdfauthor={Ziyi Xu, Chang Cai, Shuoyao Wang, Ying-Jun Angela Zhang}}
\newcommand{\C}{\mathbb C}
\newcommand{\E}{\mathbb E}
\newcommand{\CN}{\mathcal{CN}}
\newcommand{\tr}{\operatorname{tr}}
\newcommand{\hb}{\mathbf h}
\newcommand{\Ab}{\mathbf A}
\newcommand{\yb}{\mathbf y}
\newcommand{\sbv}{\mathbf s}

\newcommand{\zb}{\mathbf z}
\newcommand{\post}{\mathrm{post}}
\newcommand{\ext}{\mathrm{ext}}
\newcommand{\inp}{\mathrm{in}}
\definecolor{cocagreen}{HTML}{26745D}
\definecolor{measureblue}{HTML}{4B7494}
\definecolor{overlapgold}{HTML}{B7873E}
\definecolor{revisionblue}{HTML}{245B91}

\begin{document}
\title{Channel Collage: Scalable Diffusion-Based Prior Learning for ELAA Channel Estimation}
\author{\IEEEauthorblockN{Ziyi Xu\IEEEauthorrefmark{1}, Chang Cai\IEEEauthorrefmark{2}, Shuoyao Wang\IEEEauthorrefmark{3}, and Ying-Jun Angela Zhang\IEEEauthorrefmark{1}}
\IEEEauthorblockA{\IEEEauthorrefmark{1}Department of Information Engineering, The Chinese University of Hong Kong, Hong Kong SAR\\
\IEEEauthorrefmark{2}Department of Electrical and Computer Engineering, The University of Hong Kong, Hong Kong SAR\\
\IEEEauthorrefmark{3}College of Electronics and Information Engineering, Shenzhen University, Shenzhen, Guangdong, China\\
Emails: xz022@ie.cuhk.edu.hk, changcai@hku.hk, sywang@szu.cn, yjzhang@ie.cuhk.edu.hk}
\thanks{This work is supported in part by the General Research Fund (project number 14214122, 14202723, 14207624), Area of Excellence Scheme grant (project number AoE/E-601/22-R), and NSFC/RGC Collaborative Research Scheme (project number CRS\_HKUST603/22, CRS\_HKU702/24), all from the Research Grants Council of Hong Kong. The source code is available at \url{https://github.com/Megalovan/CoCa}.}}
\IEEEaftertitletext{\vspace{-0.8\baselineskip}}

\maketitle

\begin{abstract}
Score-based priors, combined with turbo message passing (TMP), offer a powerful approach to compressed channel recovery. For extremely large-scale antenna arrays (ELAAs), however, full-channel score learning is computationally demanding and difficult to scale across array sizes. We propose CoCa-TMP, a framework built on the principle of \emph{learning locally and inferring globally}. Motivated by overlap-based conditional independence, channel collage (CoCa) constructs a global score from only two reusable local score networks. TMP integrates the resulting denoiser with measurement-driven linear estimation through extrinsic information exchange. This design keeps the learning dimensions fixed as the array grows. Experiments show that local priors learned from 96-antenna channels transfer directly to 128- and 256-antenna arrays without retraining, achieving NMSE within 0.13--0.86~dB of the full-score references. CoCa-TMP thus enables large-scale channel recovery through small-scale prior learning.
\end{abstract}

\section{Introduction}
Extremely large-scale antenna arrays (ELAAs) offer fine spatial resolution for future wireless systems, while creating increasingly high-dimensional channels. In the uplink, limited RF chains and pilot resources restrict the number of available measurements. Channel estimation therefore often becomes an underdetermined inverse problem, where reliable recovery requires exploiting prior knowledge of the channel. Existing approaches typically exploit structural properties of the channel~\cite{DFnT} or adopt tractable probabilistic models, such as hidden Markov priors~\cite{zhu2021}. However, prescribed models may capture only part of the underlying channel statistics.

Score-based generative models offer an appealing alternative by learning channel priors directly from data. Rather than specifying an analytical distribution, they learn its score function, i.e., the gradient of the log-density~\cite{arvinte2023}. The score characterizes local variations in probability density and enables denoising under general channel distributions. To exploit this capability in compressed channel recovery, recent work integrates score-based priors into turbo message passing (TMP)~\cite{CaiJSAC, ScoringISAC}. The key idea is to separate inference into two modules: one incorporates the measurement likelihood through linear estimation, while the other exploits the learned prior through score-based denoising. Through extrinsic exchanges of channel estimates and uncertainties, the two modules iteratively refine each other's estimates.

Despite its flexibility, this approach faces two challenges when applied to ELAAs: First, learning a high-dimensional channel distribution can require substantial training data, activation memory, and computation. Second, a score network trained for a particular array size may not readily generalize to other sizes \cite{SAMBA}. Supporting different antenna deployments may therefore require training multiple full-channel score networks. This motivates a fundamental question: can we learn channel statistics locally and exploit them for inference over arrays of arbitrary length?

Our key idea is to \emph{learn locally and infer globally}. The overlap between neighboring channel blocks carries information about their shared propagation characteristics. We therefore model the non-overlapping regions as approximately conditionally independent given their overlap. This allows us to approximate the joint channel density by a product of block densities divided by overlap densities. The beauty of the score lies in its additivity: taking the log-gradient turns multiplication and division into addition and subtraction. This motivates channel collage (CoCa), which composes local scores using only two reusable networks, one for blocks and the other for overlaps, as illustrated in Fig.~\ref{fig:framework}. Learning from smaller crops reduces the learning dimension and makes better use of available channel data. A larger array simply calls for more local score evaluations, not larger networks or retraining.

We develop CoCa-TMP by integrating the collaged score into TMP for compressed channel recovery. The framework alternates between measurement-driven linear estimation and collaged score-based denoising. A randomized trace estimator facilitates uncertainty exchange without explicitly computing the denoiser Jacobian. The key advantage is that the array grows, but the learning problem does not. Experiments show that two local score networks trained on crops of 96-antenna channels can be directly reused for 128- and 256-antenna arrays without retraining, achieving an NMSE gap of only 0.13--0.86~dB to the full-score references.

\section{Compressed Linear Observation Model}
We consider the recovery of an uplink channel with $M$ antennas from compressed linear measurements. Let $\hb\in\C^{M}$ denote the channel vector. The corresponding observation model is
\begin{equation}
    \yb=\Ab\hb+\mathbf n,~~
    \mathbf n\sim\CN(\mathbf 0,\sigma^2\mathbf I_{L}),
    \label{eq:model}
\end{equation}
where $\Ab\in\C^{L\times M}$ is the known effective sensing matrix and $L<M$ is the number of measurements per channel component. The coefficients of the $M$ channel are recovered from the $L$ measurements, with compression ratio $L/M<1$. The measurement-noise variance is $\sigma^2$. This vector form provides the linear inverse-problem interface; the posterior module learns from the compressed measurement while the prior retains the distribution of $\hb$ via local score learning.

In our experiments, the effective sensing operator is assembled from partial-DFT measurements. Each component measurement matrix has orthonormal rows, so the resulting stacked operator satisfies $\Ab\Ab^H=\mathbf I_{L}$. This choice provides diverse compressed observations while keeping the linear update computationally simple.

The goal is to infer $\hb$ from $\yb$. The likelihood couples channel coefficients through $\Ab$, while the score prior captures their structured dependence across the antenna array. We combine these two sources of information through the iterative exchange described next.

\section{Scalable Inference with Collaged Scores}
\label{sec:method}
To recover $\hb$ from the compressed observation $\yb$, we need to reconcile the measurement likelihood with the channel prior. A powerful way to characterize the latter is through its score function, i.e., the gradient of the log-density, which describes the local trend of the underlying distribution. The score enables denoising under general, potentially non-Gaussian channel distributions~\cite{efron2011,arvinte2023}. Turbo message passing (TMP) provides a natural framework for exploiting this capability in inverse problems, by iteratively exchanging information between likelihood-based linear estimation and prior-based denoising~\cite{CaiJSAC,CaiTSP}. 

\begin{figure}[t]
\centering
\input{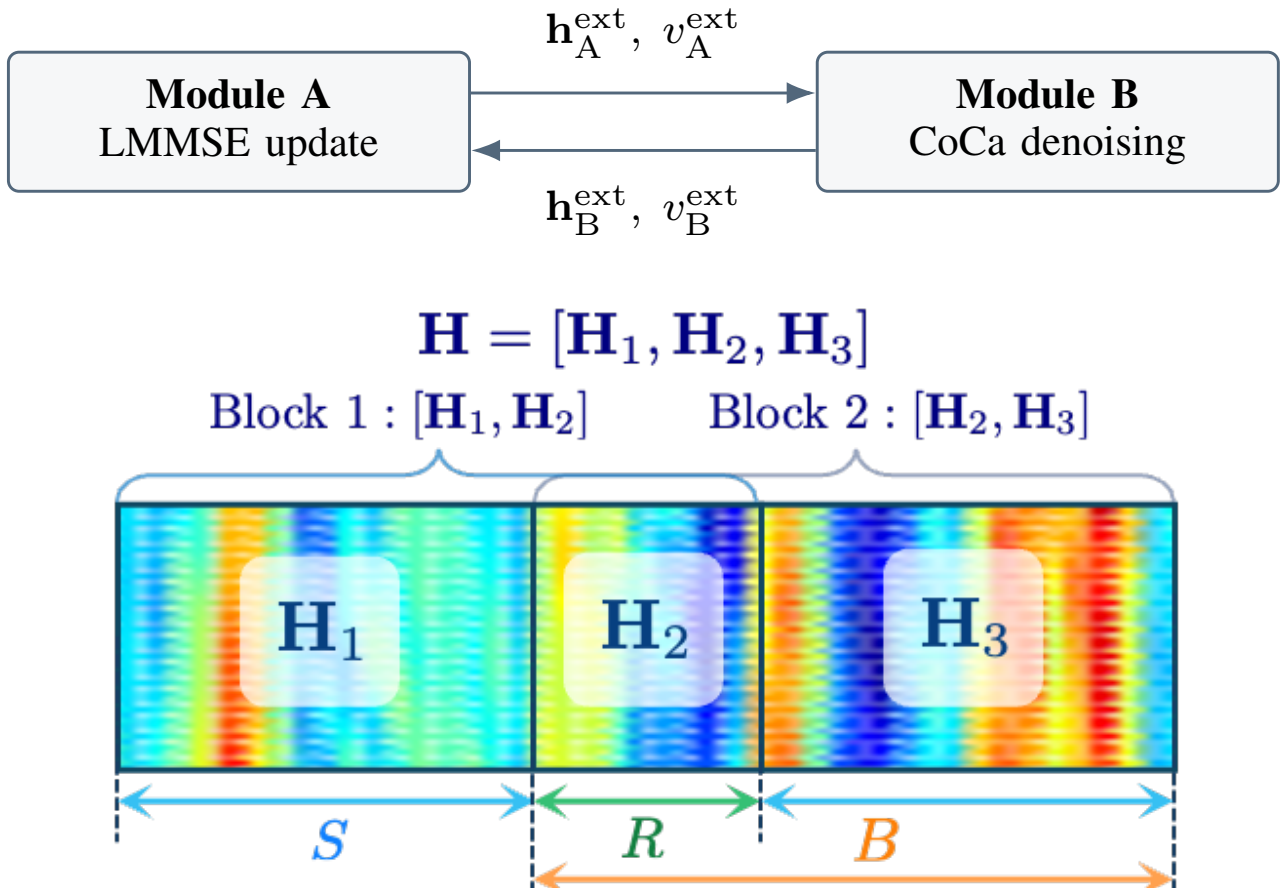}
\caption{CoCa-TMP exchanges extrinsic channel estimates and uncertainties between linear estimation and collaged denoising. The channel illustration shows three consecutive regions, with the middle region shared by two neighboring windows. The two block scores are added and the overlap score is subtracted; the same two networks serve every window in a longer array.}
\label{fig:framework}
\end{figure}

However, learning a full-channel score for ELAAs faces two challenges: the substantial learning burden associated with high-dimensional distributions, and the limited scalability of a score model trained for a specific array size. To address both challenges, we propose to learn and compose reusable local scores, allowing the denoising module to scale with the array size without retraining its score networks. The resulting CoCa-TMP framework, illustrated in Fig.~\ref{fig:framework}, enables large-scale channel recovery through small-scale prior learning.

\subsection{Two Local Networks, an Arbitrarily Long Channel}
Consider a noisy channel $\hb_v=\hb+\sqrt v\zb$, where the entries of $\zb$ are independent $\CN(0,1)$ and $v$ is the noise variance per complex coefficient. Write $p_v$ for the corresponding noisy-channel density. We use the complex score convention
\begin{equation}
    \sbv_v(\hb_v)=\nabla_{\hb_v^*}\log p_v(\hb_v).
    \label{eq:score}
\end{equation}
Cover the antenna axis by ordered windows $C_1,\ldots,C_J$ of width $B$, with adjacent overlaps $S_j=C_{j-1}\cap C_j$ of width $R<B$. For a regular layout, $M=B+(J-1)(B-R)$. Each crop retains the full channel-component dimension. One network learns the score of a $B$-antenna block and another learns the score of its $R$-antenna overlap. Crops from different positions are pooled during training, so neither network is tied to a particular antenna index. For either crop $C$, denoising score matching~\cite{vincent2011} minimizes
\begin{equation}
    \E\left[\left\|\sbv_\theta(\hb_C+\sqrt v\zb_C;v)
                   +\frac{\zb_C}{\sqrt v}\right\|_2^2\right],
    \label{eq:dsm}
\end{equation}
where the expectation covers clean crops, Gaussian perturbations, and training noise levels. The regression target is available because the perturbation is generated during training. At the population optimum, the network estimates the score of the noisy crop distribution.

An overlap carries propagation information shared by neighboring windows. Modeling the clean-channel blocks as conditionally independent across their separators gives the clique--separator approximation~\cite{lauritzen1988}
\begin{equation}
    p(\hb)\approx
    \frac{\prod_{j=1}^{J}p(\hb_{C_j})}
            {\prod_{j=2}^{J}p(\hb_{S_j})}.
    \label{eq:noisycollage}
\end{equation}
Due to the additivity of log density, this local factorization motivates the following overlap-corrected approximation to the global noisy-channel score \cite{DiffCollage}:
\begin{equation}
    \tilde{\mathbf s}(\hb_v;v)
    :=\sum_{j=1}^{J}\sbv_{C_j}(\hb_v;v)
     -\sum_{j=2}^{J}\sbv_{S_j}(\hb_v;v).
    \label{eq:collage}
\end{equation}
Here each local score is evaluated on its corresponding crop and placed at the original antenna positions, with zeros elsewhere. Thus, the implementation only crops, evaluates, and adds or subtracts local outputs.

For the three-region example $\hb=(\hb_L,\hb_S,\hb_R)$, the two windows are $(L,S)$ and $(S,R)$ as depicted in Fig. \ref{fig:framework}. Their score contributions are added, and the score on $S$ is subtracted once. The shared region therefore connects the two windows while correcting double counting. This example extends directly to any $J$: one score pass uses $J$ block evaluations and $J-1$ overlap evaluations, with no increase in either network's input size. At fixed $B,R$, local training dimensions remain constant and evaluation work grows linearly with the number of windows. Local scores can also be evaluated in parallel or in bounded-size batches.

\subsection{Module A: Measurement-Consistent Linear Estimation}
TMP alternates between Module A and the score-based Module B, as in denoiser-based message-passing architectures~\cite{CaiJSAC,fletcher2018plug}. Each module receives a Gaussian message, computes a posterior mean and average variance, and sends extrinsic information to its partner. Superscripts ${\rm in}$, ${\rm post}$, and ${\rm ext}$ denote these three roles. The scalar variance describes uncertainty per complex channel coefficient.

Module A receives $(\hb_{\rm A}^{\inp},v_{\rm A}^{\inp})$, where $v_{\rm A}^{\inp}$ is the incoming uncertainty per channel coefficient. Its vector LMMSE update is
\begin{align}
    \mathbf C_{\rm A}
    &=\left(\frac{1}{v_{\rm A}^{\inp}}\mathbf I_{M}
       +\frac{1}{\sigma^2}\Ab^H\Ab\right)^{-1},
    \label{eq:covA}\\
    \hb_{\rm A}^{\post}
    &=\hb_{\rm A}^{\inp}+\frac{1}{\sigma^2}\mathbf C_{\rm A}\Ab^H
       (\yb-\Ab\hb_{\rm A}^{\inp}),
    \label{eq:meanA}\\
    v_{\rm A}^{\post}&=\frac{1}{M}\tr\mathbf C_{\rm A}.
    \label{eq:varA}
\end{align}
The residual corrects the incoming estimate in directions measured by $\Ab$, while the normalized covariance trace summarizes the remaining uncertainty. For the row-orthonormal sensing operator used here, $\Ab\Ab^H=\mathbf I_{L}$, yielding
\begin{align}
    \hb_{\rm A}^{\post}
    &=\hb_{\rm A}^{\inp}+\frac{v_{\rm A}^{\inp}}{v_{\rm A}^{\inp}+\sigma^2}\Ab^H
       (\yb-\Ab\hb_{\rm A}^{\inp}),\nonumber\\
    v_{\rm A}^{\post}&=v_{\rm A}^{\inp}-\frac{L}{M}
       \frac{(v_{\rm A}^{\inp})^2}{v_{\rm A}^{\inp}+\sigma^2}.
    \label{eq:orthogonal}
\end{align}
These expressions avoid a matrix inversion. Even when measurement noise vanishes, the unobserved dimensions leave variance $v_{\rm A}^{\inp}(1-L/M)$; this is where the learned channel prior can help.

Module A removes the incoming Gaussian information through the extrinsic rule:
\begin{align}
    v_{\rm A}^{\ext}&=\left(\frac{1}{v_{\rm A}^{\post}}-\frac{1}{v_{\rm A}^{\inp}}\right)^{-1},\nonumber\\
    \hb_{\rm A}^{\ext}&=v_{\rm A}^{\ext}\left(
       \frac{\hb_{\rm A}^{\post}}{v_{\rm A}^{\post}}-\frac{\hb_{\rm A}^{\inp}}{v_{\rm A}^{\inp}}\right).
    \label{eq:extrinsic}
\end{align}
Module B applies the same rule with A replaced by B. The precision subtraction passes newly contributed information. A's output becomes B's input, while B's output becomes A's input at the next iteration. We initialize A with a zero vector and the average channel energy. The scalar Gaussian interface is motivated by the effective-noise description of large random mixing systems~\cite{fletcher2018plug}.

\begin{figure*}[t]
\vspace{-0cm}
\centering
\includegraphics[width=\textwidth]{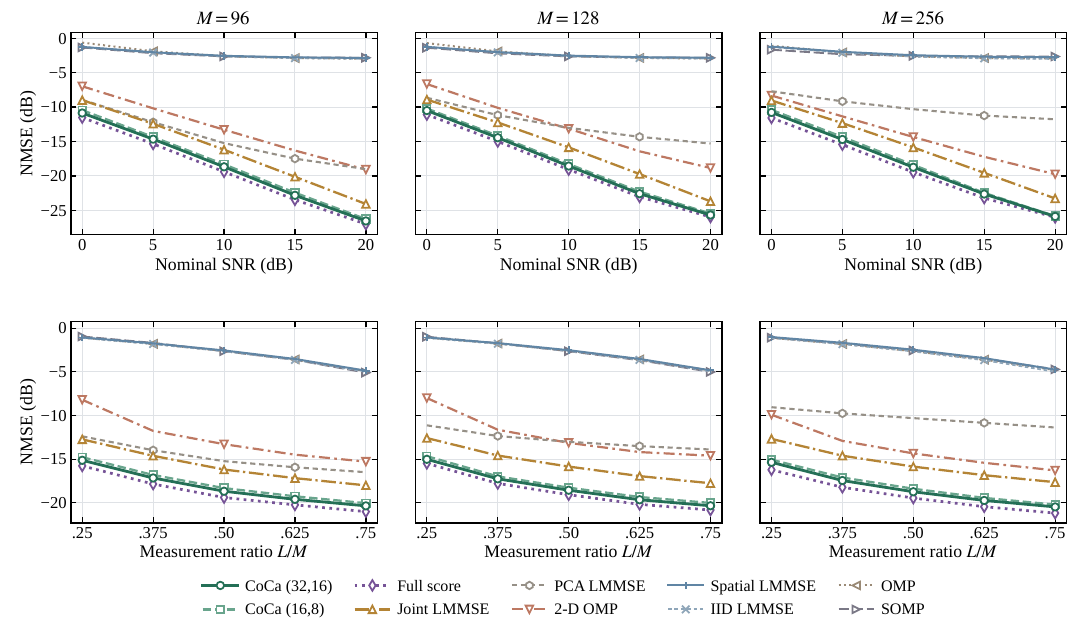}
\caption{Compressed recovery across array sizes. Top: nominal SNR sweep at $L/M=0.5$. Bottom: measurement-ratio sweep at 10 dB. Each point averages 32 paired channels; all ten methods are shown. The same local CoCa weights trained on $M=96$ antenna crops are reused at $M=128,256$. Full-score checkpoints use 60k updates at $M=96/128/256$, respectively. Closely overlapping classical curves use staggered markers at their actual sampled points.}
\label{fig:recovery}
\end{figure*}

\subsection{Module B: Collaged Denoising and Uncertainty}
Module B receives $\hb_{\rm B}^{\inp}=\hb_{\rm A}^{\ext}$ and $v_{\rm B}^{\inp}=v_{\rm A}^{\ext}$. Motivated by the state-evolution analysis of message passing under random mixing~\cite{fletcher2018plug, CaiTSP}, we approximate the extrinsic estimation error as additive white Gaussian noise. Thus, $\hb_{\rm B}^{\inp}$ can be treated as an effective observation of the form $\hb+\sqrt{v_{\rm B}^{\inp}}\zb$, where $\zb\sim\CN(\mathbf{0},\mathbf{I})$. Combining this Gaussian measurement evidence with the channel prior, Module B seeks the posterior mean and average variance of\begin{equation}
    b_{\rm B}(\hb)\propto p(\hb)
         \exp\left(-\frac{\|\hb-\hb_{\rm B}^{\inp}\|_2^2}
         {v_{\rm B}^{\inp}}\right).
    \label{eq:beliefB}
\end{equation}
The likelihood encourages agreement with A's estimate, while the prior captures the structured channel statistics. Evaluating this belief directly requires high-dimensional integration. Score-based denoising
provides a direct route to its moments: Tweedie's identity connects posterior means under Gaussian noise to noisy-channel scores~\cite{efron2011}. Using the collaged score gives the approximate mean update
\begin{equation}
    \hb_{\rm B}^{\post}
       =\mathbf d(\hb_{\rm B}^{\inp};v_{\rm B}^{\inp})
       :=\hb_{\rm B}^{\inp}
       +v_{\rm B}^{\inp}
        \tilde{\mathbf s}(\hb_{\rm B}^{\inp};v_{\rm B}^{\inp}).
    \label{eq:denoise}
\end{equation}

Compressed recovery therefore calls the same two local networks at the noise level as Eq. (\ref{eq:collage}) supplied by A. No separate full-channel network or reverse-diffusion trajectory is required within a turbo iteration.

To complete the exchange, B also needs an average posterior variance. For exact MMSE denoising under Gaussian noise, posterior covariance is linked to the denoiser Jacobian by the second-order Tweedie identity~\cite{CaiJSAC,efron2011}. Explicitly forming this high-dimensional derivative, or learning a separate second-order score, would be expensive. The scalar interface needs only its trace: the denoiser's average sensitivity to input perturbations.

We estimate this quantity using Hutchinson probes~\cite{hutchinson1989}. Draw $P$ independent complex sign probes $\zb_p\in\C^{M}$, normalized to unit variance per entry, and set
\begin{align}
    \mathbf u_p
       &=\frac{\mathbf d(\hb_{\rm B}^{\inp}
                   +\epsilon\zb_p;v_{\rm B}^{\inp})
                -\mathbf d(\hb_{\rm B}^{\inp}
                   -\epsilon\zb_p;v_{\rm B}^{\inp})}
                {2\epsilon},
       \label{eq:probe}\\
    v_{\rm B}^{\post}
       &\approx\frac{v_{\rm B}^{\inp}}{PM}
          \sum_{p=1}^{P}\langle \zb_p,\mathbf u_p\rangle_{\mathbb R}.
       \label{eq:varB}
\end{align}
Here $\langle\cdot,\cdot\rangle_{\mathbb R}$ denotes the real inner
product associated with the complex vector space. Random averaging
retains the diagonal sensitivity and cancels cross-coordinate
contributions. The normalization in~\eqref{eq:varB} gives variance per
complex coefficient; with the learned collaged denoiser it provides an
uncertainty proxy. Applying~\eqref{eq:extrinsic} then returns B's new
information to A. Damping successive messages stabilizes this
iterative refinement. Algorithm~\ref{alg:cocatmp} summarizes the
resulting recovery procedure.

\begin{algorithm}[t]
\caption{CoCa-TMP channel recovery}
\label{alg:cocatmp}
\small
\textbf{Input:} $\yb$, $\Ab$, $\sigma^2$, two local score networks, and iteration count $I$.\\
\textbf{Initialize:} $\hb_{\rm A}^{\inp}=\mathbf0$, $v_{\rm A}^{\inp}=\E\|\hb\|_2^2/M$.
\begin{enumerate}
\setlength{\itemsep}{1pt}
\setlength{\parsep}{0pt}
\item \textbf{A:} compute linear moments by~\eqref{eq:covA}--\eqref{eq:varA}, or~\eqref{eq:orthogonal} for partial-DFT sensing.
\item Pass A's extrinsic mean and variance from~\eqref{eq:extrinsic} to B as $(\hb_{\rm B}^{\inp},v_{\rm B}^{\inp})$.
\item \textbf{B:} compose local scores~\eqref{eq:collage}, denoise by~\eqref{eq:denoise}, and estimate uncertainty by~\eqref{eq:varB}.
\item Apply the same extrinsic subtraction~\eqref{eq:extrinsic} in B; damp successive messages and return the result to A.
\end{enumerate}
\textbf{Repeat} steps 1--4 for $I$ iterations; \textbf{return} $\hb_{\rm B}^{\post}$.
\end{algorithm}

\section{Numerical Results}
\label{sec:results}
\subsection{Setup and Baselines}
We use the QuaDRiGa-based 3GPP NR-CDL-C channel setup~\cite{quadriga2023} at 2.6 GHz with $M\in\{96,128,256\}$ antennas. Each channel is normalized to unit average coefficient power. The effective sensing matrix $\Ab$ is assembled from partial-DFT measurement blocks, each formed by selecting $L$ distinct rows from the unitary DFT matrix $\mathbf F_M$. We define nominal SNR as $-10\log_{10}\sigma^2$ and the measurement ratio as $\delta=L/M$. The SNR sweep uses $\delta=0.5$; the ratio sweep uses 10 dB nominal SNR.

All score models use the NCSNv2 backbone~\cite{song2020}. CoCa uses $(B,R)=(32,16)$, with $(16,8)$ as a smaller alternative. Each pair is trained on crops from 96-antenna channels for 60,000 updates, frozen, and reused at all three array sizes. Full-score references use 60,000 updates at $M=96,128$ and 30,000 at $M=256$; the 128-antenna reference is trained natively at that width. Score-based recovery uses 15 turbo iterations, damping 0.5, and two Hutchinson probes. Each condition averages 32 test channels, with the same channels, sensing matrices, and noise shared across methods. We average the normalized squared error $\|\widehat{\hb}-\hb\|_2^2/\|\hb\|_2^2$ in linear units before conversion to dB.

The baselines include full score in the same TMP loop; LMMSE with the full channel covariance; joint PCA-LMMSE of rank 256; spatial LMMSE; i.i.d.-prior LMMSE; OMP; simultaneous OMP (SOMP); and two-dimensional OMP on a $2\times$ oversampled grid. Gaussian statistics use 2,048 training channels. Sparse support sizes are selected on separate validation channels. Joint LMMSE and 2-D OMP provide stronger comparisons than antenna-wise or independently sparse recovery alone.

\subsection{Performance and Scalability}
\subsubsection{\textbf{How robust is recovery to measurement noise}}
As shown in Fig.~\ref{fig:recovery} (top), CoCa closely follows the full-score performance across the entire SNR range. At $M=128$, its NMSE improves from $-10.50$ to $-25.67$~dB, with the gap to full score narrowing from 0.59 to 0.29~dB. Across all noise and measurement-ratio sweeps, CoCa stays within 0.13--0.86~dB of full score and outperforms joint-covariance LMMSE by 1.59--3.07~dB, highlighting the value of learned priors.

\subsubsection{\textbf{How far can the observations be compressed}}
Figure~\ref{fig:recovery} (bottom) shows that CoCa remains competitive even under aggressive compression. At $M=128$, it achieves $-15.02$~dB NMSE with only one measurement per four channel coefficients ($L/M=0.25$). As $L/M$ increases to 0.75, the NMSE improves to $-20.34$~dB. The gap to full score remains within 0.54~dB throughout the sweep.

\begin{table}[t]
\centering
\caption{Reusing the Same Two Local Priors Across Array Sizes}
\label{tab:transfer}
\setlength{\tabcolsep}{4.2pt}
\begin{tabular}{@{}ccrrr@{}}
\toprule
$M$ & Windows $J$ & CoCa NMSE & Full NMSE & Gap \\
 & $(32,16)$ & (dB) & (dB) & (dB) \\
\midrule
96  & 5  & $-18.67$ & $-19.39$ & 0.72 \\
128 & 7  & $-18.56$ & $-19.07$ & 0.51 \\
256 & 15 & $-18.73$ & $-19.45$ & 0.72 \\
\bottomrule
\end{tabular}
\par\smallskip
\small Nominal SNR 10 dB, $L/M=0.5$. All CoCa rows use the same $32\times32$ and $16\times32$ score networks trained at $M=96$.
\end{table}

\subsubsection{\textbf{Can small local priors serve large arrays}}
Table~\ref{tab:transfer} reveals the key advantage of CoCa: growing the array from 96 to 256 antennas requires more windows (5 to 15), but no additional training. At $M=256$, the two local networks operate on only $1/8$ and $1/16$ of the full-channel input, yet achieve $-18.73$~dB NMSE. Even the smaller $(16,8)$ configuration trails $(32,16)$ by only 0.05--0.42~dB across all sweeps. In essence, the array grows, but the learning problem does not.

\begin{figure}[t]
\centering
\includegraphics[width=\columnwidth]{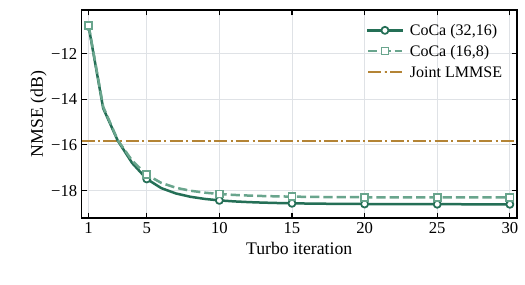}
\caption{Measured convergence at $M=128$, nominal SNR 10 dB, and $L/M=0.5$, averaged over the same 32 channels. The joint LMMSE solution is shown for reference.}
\label{fig:convergence}
\end{figure}

\smallskip
\subsubsection{\textbf{How many turbo exchanges are needed}}
As shown in Fig.~\ref{fig:convergence}, at $M=128$, 10~dB SNR, and $L/M=0.5$, CoCa $(32,16)$ improves from $-10.82$ to $-18.43$~dB NMSE within ten iterations. Doubling the iteration count from 15 to 30 yields only 0.04~dB of additional improvement (about 0.01~dB for $M=96$ and $256$). Thus, 15 turbo exchanges suffice to capture nearly all the observed performance gains.

\section{Conclusion}
CoCa-TMP combines measurement-driven linear estimation with a prior assembled from two reusable local score networks. Overlap correction connects neighboring windows, while extrinsic mean and variance exchange turns the resulting denoiser into a compressed-channel recovery method. Experiments show near-full-score accuracy and direct transfer from 96 to 256 antennas without retraining the local priors. The framework separates array-scale inference from local learning and provides a scalable prior for compressed channel recovery.

\bibliographystyle{IEEEtran}
\bibliography{bibtex}

\begin{thebibliography}{10}
\providecommand{\url}[1]{#1}
\csname url@samestyle\endcsname
\providecommand{\newblock}{\relax}
\providecommand{\bibinfo}[2]{#2}
\providecommand{\BIBentrySTDinterwordspacing}{\spaceskip=0pt\relax}
\providecommand{\BIBentryALTinterwordstretchfactor}{4}
\providecommand{\BIBentryALTinterwordspacing}{\spaceskip=\fontdimen2\font plus
\BIBentryALTinterwordstretchfactor\fontdimen3\font minus \fontdimen4\font\relax}
\providecommand{\BIBforeignlanguage}[2]{{%
\expandafter\ifx\csname l@#1\endcsname\relax
\typeout{** WARNING: IEEEtran.bst: No hyphenation pattern has been}%
\typeout{** loaded for the language `#1'. Using the pattern for}%
\typeout{** the default language instead.}%
\else
\language=\csname l@#1\endcsname
\fi
#2}}
\providecommand{\BIBdecl}{\relax}
\BIBdecl

\bibitem{DFnT}
Z.~Xu, S.~Wang, and Y.-J.~A. Zhang, ``Near field sparse representation and dictionary design using discrete fresnel transform,'' \emph{IEEE Trans. Wireless Commun.}, vol.~25, pp. 6760--6773, 2026.

\bibitem{zhu2021}
Y.~Zhu, H.~Guo, and V.~K.~N. Lau, ``Bayesian channel estimation in multi-user massive {MIMO} with extremely large antenna array,'' \emph{IEEE Trans. Signal Process.}, vol.~69, pp. 5463--5478, 2021.

\bibitem{arvinte2023}
M.~Arvinte and J.~I. Tamir, ``{MIMO} channel estimation using score-based generative models,'' \emph{IEEE Trans. Wireless Commun.}, vol.~22, no.~6, pp. 3698--3713, Jun. 2023.

\bibitem{CaiJSAC}
C.~Cai, W.~Jiang, X.~Yuan, and Y.-J.~A. Zhang, ``Joint activity detection and channel estimation for massive connectivity: Where message passing meets score-based generative priors,'' \emph{IEEE J. Sel. Areas Commun.}, vol.~44, pp. 3575--3590, 2026.

\bibitem{ScoringISAC}
L.~Chen, C.~Cai, H.~Yang, X.~Yuan, and Y.-J.~A. Zhang, ``Scoring {ISAC}: Benchmarking integrated sensing and communications via score-based generative modeling,'' \emph{J. Commun. Inf. Netw.}, vol.~10, no.~3, pp. 224--245, 2025.

\bibitem{SAMBA}
Z.~Xu, S.~Wang, and Y.-J.~A. Zhang, ``Scenario-adaptive meta-learning for {mmWave} beam alignment,'' \emph{IEEE Trans. Wireless Commun.}, vol.~24, no.~4, pp. 3192--3208, Apr. 2025.

\bibitem{efron2011}
B.~Efron, ``{Tweedie}'s formula and selection bias,'' \emph{J. Amer. Stat. Assoc.}, vol. 106, no. 496, pp. 1602--1614, 2011.

\bibitem{CaiTSP}
C.~Cai, H.~Jiang, X.~Yuan, and Y.-J.~A. Zhang, ``Score-based turbo message passing for plug-and-play compressive imaging,'' \emph{IEEE Trans. Signal Process.}, vol.~74, pp. 3536--3552, 2026.

\bibitem{vincent2011}
P.~Vincent, ``A connection between score matching and denoising autoencoders,'' \emph{Neural Comput.}, vol.~23, no.~7, pp. 1661--1674, 2011.

\bibitem{lauritzen1988}
S.~L. Lauritzen and D.~J. Spiegelhalter, ``Local computations with probabilities on graphical structures and their application to expert systems,'' \emph{J. R. Stat. Soc. B (Methodol.)}, vol.~50, no.~2, pp. 157--194, 1988.

\bibitem{DiffCollage}
Q.~Zhang, J.~Song, X.~Huang, Y.~Chen, and M.-Y. Liu, ``{DiffCollage}: Parallel generation of large content with diffusion models,'' in \emph{Proc. IEEE/CVF Conf. Comput. Vis. Pattern Recognit. (CVPR)}, 2023, pp. 10\,188--10\,198.

\bibitem{fletcher2018plug}
A.~K. Fletcher, P.~Pandit, S.~Rangan, S.~Sarkar, and P.~Schniter, ``Plug-in estimation in high-dimensional linear inverse problems: A rigorous analysis,'' \emph{Advances in Neural Information Processing Systems}, vol.~31, 2018.

\bibitem{hutchinson1989}
M.~F. Hutchinson, ``A stochastic estimator of the trace of the influence matrix for {Laplacian} smoothing splines,'' \emph{Commun. Statist. Simul. Comput.}, vol.~18, no.~3, pp. 1059--1076, 1989.

\bibitem{quadriga2023}
S.~Jaeckel, L.~Raschkowski, K.~B{\"o}rner, L.~Thiele, F.~Burkhardt, and E.~Eberlein, ``{QuaDRiGa}---quasi deterministic radio channel generator, user manual and documentation,'' Fraunhofer Heinrich Hertz Institute, Berlin, Germany, Tech. Rep. v2.8.1, 2023.

\bibitem{song2020}
Y.~Song and S.~Ermon, ``Improved techniques for training score-based generative models,'' in \emph{Adv. Neural Inf. Process. Syst.}, vol.~33, 2020, pp. 12\,438--12\,448.

\end{thebibliography}

\end{document}